\documentclass[aps,prb,twocolumn,superscriptaddress,10pt,footinbib,nobibnotes,altaffilsymbol]{revtex4-2}

\usepackage{graphicx}
\usepackage{amssymb, amsmath}
\usepackage[utf8]{inputenc}
\usepackage[T1]{fontenc}
\usepackage{enumerate}
\usepackage{hyperref}
\usepackage{braket}
\usepackage{amsmath}
\usepackage{mathdots}
\usepackage{orcidlink}
\usepackage{xcolor}
\usepackage[normalem]{ulem}

\makeatletter
\let\oldfnsymbol\@fnsymbol
\renewcommand{\@fnsymbol}[1]{%
    \ifnum#1=1\relax
        \ensuremath{\dagger}%
    \else
        \oldfnsymbol{#1}%
    \fi}
\makeatother

\newcommand{\bonnpi}{Physikalisches Institut, Universität Bonn, Nussallee 12, 53115 Bonn, Germany}
\newcommand{\Salernodf}{Dipartimento di Fisica ‘‘E.R. Caianiello’’, Università degli Studi di Salerno and INFN, Sezione di Napoli, Gruppo collegato di Salerno, Via Giovanni Paolo II, 132, I-84084 Fisciano (Sa), Italy}
\newcommand{\cnr}{CNR/SPIN, Fisciano (Sa), 84084, Italy}

\usepackage{xcolor}

\begin{document}
\title{Thermal characterization of the Higgs mode in thermally biased asymmetric Josephson junctions under terahertz irradiation}

\author{Vincenzo Bruno\,\orcidlink{0009-0002-4358-6235}}
\email[]{vbruno@unisa.it}
\affiliation{\Salernodf}
\affiliation{\bonnpi}

\author{Claudio Guarcello\,\orcidlink{0000-0002-3683-2509}}
\affiliation{\Salernodf}

\author{Roberta Citro\,\orcidlink{0000-0002-3896-4759}}
\affiliation{\Salernodf}
\affiliation{\cnr}

\date{\today}

\begin{abstract}

We investigate the ac and dc thermal response of an
asymmetric Josephson tunnel junction under a temperature
bias and terahertz irradiation of one superconducting
electrode.
Within the quasiclassical Keldysh--Usadel framework,
we separate the direct electromagnetic contribution
from the response mediated by the superconducting
Higgs amplitude mode.
At first order in the irradiation strength, the thermal
current oscillates at twice the driving frequency.
Its Higgs contribution exhibits a prominent resonance
at $\hbar\omega=\Delta_L(T_L)$ whose thermal signature
can be controlled by the superconducting phase difference
and gap asymmetry.
Nonlinear mixing of the first-order response generates
a second-order dc correction that survives averaging
over one driving period.
We resolve this correction into direct electromagnetic,
mixed field--Higgs, and purely Higgs contributions,
and identify the latter as the dominant source of
the resonant enhancement for the observables considered.
Depending on the driving frequency, irradiation can
enhance or suppress the average thermal current
relative to the nonirradiated Maki--Griffin value.
Gap asymmetry controls the conversion of the driven
order-parameter response into thermal transport.
These results identify coherent thermal transport
as a complementary probe of superconducting
amplitude dynamics.
\end{abstract}

\maketitle

\section{Introduction}
\label{sec:introduction}

In conventional superconductors, the formation of Cooper pairs gives
rise to dissipationless charge transport
\cite{tinkham2004introduction}.
Although the condensate carries no entropy, its
macroscopic phase can
coherently control the thermal current carried by quasiparticles
\cite{giazotto2006opportunities,Golubev2013JosephsonThermal}.
Following the discovery of the Josephson effect
\cite{josephson1962possible,barone1982physics}, Maki and Griffin
predicted that a temperature bias across a superconducting tunnel
junction produces a thermal current controlled by the phase difference
$\varphi$ between its electrodes~\cite{maki1965entropy}. This
phase-dependent thermal transport was later demonstrated in a
Josephson thermal interferometer~\cite{giazotto2012josephson},
establishing the experimental basis for coherent caloritronics,
where superconducting phase coherence is exploited
to control thermal transport
~\cite{Giazotto2013ThermalDiffraction,
Guarcello2016ThermalDiffraction,martinez2014coherent,
fornieri2017towards,pekola2021colloquium,Guarcello2018Solitonic,HwangSothmann2020}.

Beyond phase control, time-dependent electromagnetic fields
offer additional means of manipulating thermal transport in
superconducting systems~\cite{Kopnin2008Influence,
Golubev2013JosephsonThermal,Virtanen2014Thermal,
Solinas2016Microwave,Virtanen2017Spectral,Guarcello2018Phase}.
Of particular interest is the terahertz and subterahertz
frequency range, where electromagnetic radiation can modify
the quasiparticle spectrum~\cite{Semenov2016Coherent}
and selectively excite collective modes in superconductors
\cite{Nicoletti2016Nonlinear,Cavalleri2018Photo,
Liu2024Josephson}.
Among these excitations, the Higgs mode has attracted
considerable attention
\cite{varma2002higgs,pekker2015amplitude,
beekman2019introduction,shimano2020higgs}.
It corresponds to a collective oscillation of the amplitude
of the complex order parameter~\cite{Cea2015Amplitude}.
Its nonlinear coupling to electromagnetic radiation
\cite{tsuji2015theory,Cea2016Nonlinear,
Silaev2019Nonlinear,Derendorf2024Nonlinear}
has enabled the investigation of its dynamics through
terahertz and phase-resolved spectroscopy
~\cite{matsunaga2013higgs,matsunaga2014light,
matsunaga2017polarization,katsumi2018higgs,chu2020phase,
TsujiNomura2020Higgs,Schwarz2021Phase}.

Recent theoretical studies have explored transport signatures
of the Higgs mode in superconducting hybrid structures.
These include Higgs-induced spin and charge currents
\cite{silaev2020spin} and electrical transport signatures
in normal-metal--superconductor and ballistic hybrid junctions
\cite{tang2020signatures,vallet2023higgs}.
In Josephson junctions, the Higgs mode has been shown to
modify the charge current under terahertz irradiation
\cite{vallet2024anderson}.
Further signatures have been predicted in higher harmonics
of the AC Josephson current in the absence of irradiation
~\cite{lahiri2025ac}, as well as in the
current-phase relation and Shapiro response of irradiated
junctions~\cite{lahiri2026signatures}.
Experimentally, signatures of the Higgs mode have been
observed in the optical conductivity of current-carrying
superconducting films~\cite{Nakamura2019Infrared}
and, more recently, in the microwave impedance of
superconducting nanostructures~\cite{marian2025higgs}.

Despite these advances, the role of the Higgs mode in coherent
thermal transport remains largely unexplored.
Investigating this connection is particularly appealing because
thermal and thermoelectric transport are sensitive to the quasiparticle
spectrum and order-parameter properties of superconductors~\cite{giazotto2006opportunities,Guarcello2023Symmetries,Arrachea2025Thermoelectric}, while low-temperature thermometry provides a sensitive
means of detecting small variations in electronic temperature~\cite{feshchenko2015thermometry,karimi2024bolometric}.
In this work, we investigate thermal transport in an
asymmetric SIS Josephson junction subjected to terahertz
irradiation, in the presence of a temperature bias and at zero
voltage.
By developing a perturbative approach at first and second
order in the irradiation strength, we characterize both the AC
and DC thermal responses of the junction.
In particular, we show that the contribution of the Higgs mode
manifests itself in both the oscillating thermal current and
the thermal current averaged over a drive period.
We disentangle the direct electromagnetic contribution from
those involving the Higgs mode and investigate how the gap
asymmetry and superconducting phase difference affect
their resonant enhancement.

The paper is organized as follows.
In Sec.~\ref{sec2:model-methods}, we introduce the model
and develop the perturbative formalism.
In Sec.~\ref{sec3:thermal-properties}, we characterize
the leading AC thermal response at $2\omega$
and investigate its dependence on the superconducting
phase difference, gap asymmetry, and driving frequency.
In Sec.~\ref{sec4}, we examine the DC
thermal response at second order in the irradiation
strength and characterize the resulting resonant structures in
the thermal current averaged over a drive period.
Finally, we present our conclusions in
Sec.~\ref{sec5:conclusion}.

\begin{figure}[t!]
    \centering
    \includegraphics[width=0.4\textwidth]{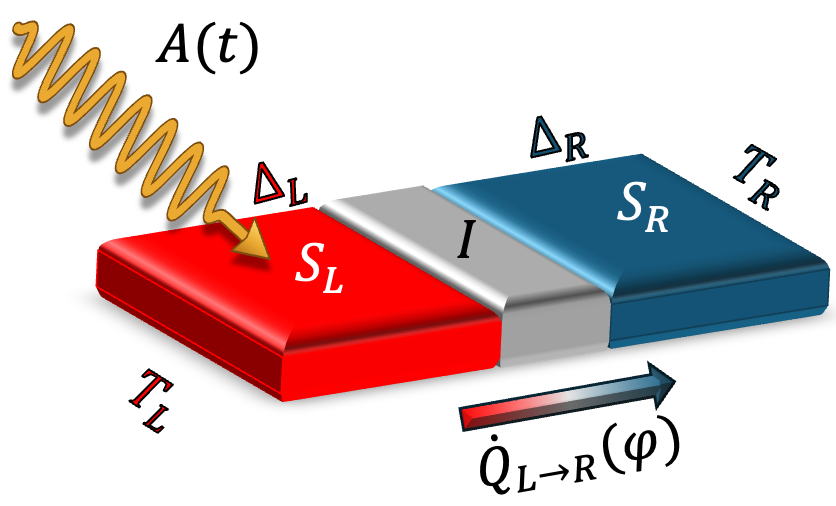}
    \caption{
        Schematic of an asymmetric SIS Josephson junction.
        The superconducting electrodes $S_L$ and $S_R$, illustrated as different materials with equilibrium gaps $\Delta_L$ and $\Delta_R$, respectively, are
        separated by an insulating barrier with conductance $G_t$ and maintained at
        temperatures $T_L>T_R$.
        The left electrode is subjected to a monochromatic
        electromagnetic drive described by the vector potential
        $A(t)$.
        The thermal current
        $\dot{Q}_{L\rightarrow R}$ is defined as positive
        from $S_L$ to $S_R$.
    }
    \label{fig:1}
\end{figure}

\section{Model and methods}
\label{sec2:model-methods}
We consider an SIS junction as schematized in Fig.~\ref{fig:1}.
The junction consists of two conventional $s$-wave superconducting electrodes in the diffusive regime, labelled $L$ and $R$,
coupled through an insulating barrier with normal-state
tunnel conductance $G_t$.
The electrodes are maintained at temperatures $T_L>T_R$,
and their superconducting phases are denoted by $\phi_L$
and $\phi_R$, respectively.
We assume zero voltage bias and a time-independent
phase difference
\begin{equation}
    \varphi=\phi_L-\phi_R.
    \label{eq:phase-difference}
\end{equation}
As shown in Fig.~\ref{fig:1}, the left electrode is
subjected to a spatially uniform monochromatic drive, linearly polarized parallel to the junction interface, given by
\begin{equation}
    A(t)=A_0\cos(\omega t),
    \label{eq:drive}
\end{equation}
where $\omega$ is the angular frequency and $A_0$ its amplitude.
The drive is confined to the left electrode, and the induced AC voltage across the tunnel barrier is assumed
negligible, consistently with the fixed phase difference.
The equilibrium gaps are denoted by
\begin{equation}
    \Delta_L\equiv\Delta_L(T_L),
    \qquad
    \Delta_R\equiv\Delta_R(T_R),
    \label{eq:equilibrium-gaps}
\end{equation}
and their zero-temperature values by
$\Delta_{L,0}$ and $\Delta_{R,0}$.
We parameterize the material asymmetry at zero temperature through
\begin{equation}
    \Delta_{R,0}=\Delta_{L,0}-\delta,
    \qquad
    0 \le |\delta| <\Delta_{L,0}.
    \label{eq:gap-asymmetry}
\end{equation}
Superconducting gap asymmetry under a thermal bias affects the Josephson response~\cite{Guarcello2019Critical,Guarcello2019Threshold} and quasiparticle charge transport, where nonlinear thermoelectric effects can emerge~\cite{Marchegiani2020Nonlinear,Marchegiani2020Engine,Guarcello2023APL}. In practice, gap asymmetry can be engineered using different superconducting materials or proximity-coupled bilayers, whose effective gaps can be tailored through the layer thicknesses and interface properties~\cite{Brammertz2001Bilayers,Steffen2023GapEngineered}.
Within the weak-coupling limit of BCS theory,
$\Delta_{j,0}\simeq1.764\,k_{\mathrm B}T_{c,j}$,
with $j=L,R$ \cite{tinkham2004introduction}.
In the numerical calculations, we use the BCS interpolation
$\Delta_j(T)=\Delta_{j,0}\tanh[1.74\sqrt{T_{c,j}/T-1}]$
for $0<T<T_{c,j}$, where $k_{\mathrm B}$ is the Boltzmann constant.

The superconducting amplitude mode can be resonantly excited by tuning the irradiation frequency.
In the weak-coupling BCS regime, its characteristic energy
is set by the equilibrium superconducting gap,
$\hbar\omega_H=2\Delta_L(T_L)$.
Since the leading coupling of the electromagnetic field
to the order-parameter amplitude is quadratic in the
vector potential \cite{shimano2020higgs}, irradiation at
frequency $\omega$ induces a gap modulation at $2\omega$.
The resonance condition is therefore
$\omega_H=2\omega$~\cite{tsuji2015theory}, yielding
\begin{equation}
    \hbar\omega=\Delta_L(T_L).
    \label{eq:higgs-frequency-condition}
\end{equation}
Thus, the driving frequency required for resonant
excitation of the Higgs mode depends on the
superconducting material and the operating temperature.
For superconducting gaps on the millielectronvolt scale,
this corresponds to irradiation in the subterahertz
or terahertz range. 
The irradiation-induced depairing energy scale is
\begin{equation}
    W_A=\frac{D_Le^2A_0^2}{\hbar},
\end{equation}
where $D_L$ is the diffusion coefficient of the left electrode
and $e$ is the magnitude of the electron charge.
We define the irradiation strength through the dimensionless parameter
\begin{equation}
    \alpha
    =
    \frac{W_A}{\Delta_L}
    =
    \frac{D_Le^2A_0^2}{\hbar\Delta_L}.
    \label{eq:perturbative-parameter}
\end{equation}
We consider frequencies near the left superconducting gap--such that the condition~(\ref{eq:higgs-frequency-condition}) is met--and a regime of weak driving, namely
\begin{equation}
    W_A\ll\hbar\omega\sim\Delta_L,
    \qquad
    \alpha\ll\frac{\hbar\omega}{\Delta_L}\sim1.
    \label{eq:weak-drive}
\end{equation}
The parameter $\alpha$ therefore serves as our perturbative expansion parameter. We approximate the time-dependent gap of the irradiated electrode as~\cite{shimano2020higgs, vallet2024anderson}
\begin{equation}
    \Delta_L(t)
    =
    \Delta_L
    +
    \Delta_2(\omega)e^{-2i\omega t}
    +
    \Delta_2^{*}(\omega)e^{2i\omega t}.
    \label{eq:gap-first-order}
\end{equation}
The amplitude $\Delta_2(\omega)$, with $\Delta_2/\Delta_L=O(\alpha)$, determined self-consistently (see Appendix~\ref{app:first-order-current}), exhibits a pronounced
peak at the Higgs resonance defined by
Eq.~\eqref{eq:higgs-frequency-condition}
\cite{tang2020signatures,vallet2024anderson}, whereas away from
resonance it remains negligible compared with the equilibrium gap
$\Delta_L$.  In principle, the irradiation also generates a
small static correction to $\Delta_L$
\cite{ChangScalapino1977Gap,Tikhonov2018Microwave}, that can be regarded as a renormalization of the equilibrium gap $\Delta_L$ and absorbed in it~\cite{tang2020signatures,silaev2020spin}.

\subsection{Thermal current in the diffusive regime}

We compute the thermal current through the junction
using quasiclassical circuit theory \cite{belzig1999quasiclassical}, following an
approach analogous to that employed in
Ref.~\cite{vallet2024anderson} for the Josephson current.
The thermal current is expressed in terms of the
quasiclassical Green's functions of the two superconducting
electrodes as
\begin{equation}
    \dot Q(t)
    =
    \frac{G_t}{16e^2}
    \int_{-\infty}^{+\infty}d\epsilon\,\epsilon\,
    \left\langle
        \operatorname{Tr}_{N}
        \left\{
            \hat\tau_0
            \left[
                \check g_L,\check g_R
            \right]_{\circ}^{K}
        \right\}
    \right\rangle_{p_F}.
    \label{Circuit_theory_thermalcurrent}
\end{equation}
Here, $\epsilon$ is measured from the common electrochemical potential and $p_F$ denotes the Fermi momentum. The superscript $K$ selects the Keldysh component,
and $\operatorname{Tr}_{N}$ denotes the trace over
particle--hole Nambu space.
The angular average of the quantity $X$ over the Fermi surface ($\Omega_p$) is defined by
\begin{equation}
    \langle X\rangle_{p_F}
    =
    \int\frac{d\Omega_p}{4\pi}\,X.
    \label{eq:fermi-surface-average}
\end{equation}
The commutator in
Eq.~\eqref{Circuit_theory_thermalcurrent}
is formed using time convolutions,
\begin{equation}
    [X,Y]_{\circ}
    =
    X\circ Y-Y\circ X,
\end{equation}
where the convolution is defined by
\begin{equation}
    (X\circ Y)(t,t')
    =
    \int_{-\infty}^{+\infty}dt_1\,
    X(t,t_1)Y(t_1,t').
    \label{eq:time-convolution}
\end{equation}
The quasiclassical Green's functions
$\check g_j(\mathbf r;t,t')$, with $j=L,R$, have the
triangular structure
\begin{equation}
    \check g_j
    =
    \begin{pmatrix}
        \hat g_j^R & \hat g_j^K \\
        0 & \hat g_j^A
    \end{pmatrix}.
    \label{eq:quasiclassical_keldysh_blocks}
\end{equation}
The retarded, advanced, and Keldysh components,
$\hat g_j^R$, $\hat g_j^A$, and $\hat g_j^K$,
are $2\times2$ matrices acting in Nambu space.
We use the Nambu identity matrix $\hat\tau_0$ and
the Pauli matrices $\hat\tau_1$, $\hat\tau_2$,
and $\hat\tau_3$,
\begin{equation}
\begin{aligned}
    \hat\tau_0 &=
    \begin{pmatrix}
        1 & 0 \\ 0 & 1
    \end{pmatrix},
    &
    \hat\tau_1 &=
    \begin{pmatrix}
        0 & 1 \\ 1 & 0
    \end{pmatrix},
    \\[4pt]
    \hat\tau_2 &=
    \begin{pmatrix}
        0 & -i \\ i & 0
    \end{pmatrix},
    &
    \hat\tau_3 &=
    \begin{pmatrix}
        1 & 0 \\ 0 & -1
    \end{pmatrix}.
    \label{eq:nambu_pauli_matrices}
\end{aligned}
\end{equation}
Their extensions to the full Nambu--Keldysh space are
\begin{equation}
    \check\tau_i
    =
    \hat 1_K\otimes\hat\tau_i
    =
    \begin{pmatrix}
        \hat\tau_i & 0 \\
        0 & \hat\tau_i
    \end{pmatrix},
    \qquad i=0,1,2,3,
\end{equation}
where $\hat 1_K$ is the identity in Keldysh space.

We consider the diffusive regime, in which the elastic
mean free path $l$ is much shorter than the
superconducting coherence length $\xi_0$.
In this limit, impurity scattering makes the
quasiclassical Green's function approximately isotropic
on the Fermi surface, and the Green's functions of both electrodes obey the Usadel
equation~\cite{usadel1970generalized,belzig1999quasiclassical}.
Suppressing the electrode index $j\in\{L,R\}$, we write
\begin{equation}
\begin{split}
    &-i\hbar D\,
    \boldsymbol{\nabla}\cdot
    \left(
        \check g\circ\boldsymbol{\nabla}\check g
    \right)
    +
    \left\{
        i\hbar\check\tau_3\partial_t,\check g
    \right\}
    \\
    &\quad+
    \left[
        \Delta(t)e^{i\theta\check\tau_3}
        i\check\tau_2,\check g
    \right]_{\circ}
    =0.
    \label{Usadel, equation}
\end{split}
\end{equation}
Here, $\Delta(t)$ is the superconducting gap amplitude
and $\theta$ is the phase of the electrode under
consideration, namely either $\phi_L$ or $\phi_R$.
For an isotropic three-dimensional Fermi surface,
the diffusion coefficient is
\begin{equation}
    D=\frac{v_Fl}{3},
\end{equation}
where $v_F$ is the Fermi velocity.

The electromagnetic field enters the Usadel equation
through the minimal-coupling substitution
\begin{equation}
    \boldsymbol{\nabla}
    \longrightarrow
    \boldsymbol{\nabla}
    -\frac{ie}{\hbar}
    [A(t)\check\tau_3,\,\cdot\,]_{\circ}.
    \label{eq:minimal-coupling}
\end{equation}
We seek spatially homogeneous solutions for the bulk
electrodes, for which
$\boldsymbol{\nabla}\check g=0$. Thus, Eq.~\eqref{Usadel, equation} becomes
\begin{equation}
\begin{split}
    &\frac{iDe^2}{\hbar}
    \Big[
        A\check\tau_3\circ\check g
        \circ A\check\tau_3\circ\check g
        -
        \check g\circ A\check\tau_3
        \circ\check g\circ A\check\tau_3
    \Big]
    \\
    &\quad
    +\left\{
        i\hbar\check\tau_3\partial_t,\check g
    \right\}
    +\left[
        \Delta(t)e^{i\theta\check\tau_3}
        i\check\tau_2,\check g
    \right]_{\circ}
    =0.
    \label{eq:homogeneous-driven-usadel}
\end{split}
\end{equation}

The Usadel equation is supplemented by the
normalization condition
\begin{equation}
    (\check g\circ\check g)(t,t')
    =
    \check\tau_0\,\delta(t-t'),
    \label{eq:quasiclassical-normalization}
\end{equation}
and by the gap self-consistency equation
\begin{equation}
    \Delta(t)
    =
    -\frac{i\pi\hbar\lambda}{4}
    \operatorname{Tr}_{N}
    \left[
        \left\langle
            \hat\tau_2\hat g^K(t,t)
        \right\rangle_{p_F}
    \right].
    \label{eq:gap-self-consistency}
\end{equation}
Here, $\lambda$ is the dimensionless attractive
pairing constant.
The self-consistency condition follows from the
BCS mean-field definition of the pair potential \cite{tinkham2004introduction}.

\subsection{Perturbative approach}

To construct the perturbative solution, we introduce
the Fourier representation of the two-time Green's function,
\begin{equation}
    \check g(t,t')
    =
    \sum_{n\in\mathbb Z}
    \int_{-\infty}^{+\infty}
    \frac{d\epsilon}{2\pi\hbar}\,
    e^{i\epsilon t'/\hbar}
    e^{-i\epsilon_n t/\hbar}
    \check g_n(\epsilon),
    \label{eq:fourier-green-function}
\end{equation}
where $\epsilon_n=\epsilon+n\hbar\omega$.
We denote the equilibrium Green's function of the left
electrode by $\check g_L^{(0)}(\epsilon)$ and its
equilibrium gap by $\Delta_L=\Delta_L(T_L)$.
Superscripts $(1)$ and $(2)$ identify the coefficients of
$\alpha$ and $\alpha^2$, respectively, with these powers extracted.
The Green's function at first order can then be written as

\begin{equation}
\begin{aligned}
    \check g_L(t,t')\simeq{}&
    \int_{-\infty}^{+\infty}\frac{d\epsilon}{2\pi\hbar}\,
    e^{-i\epsilon(t-t')/\hbar}
    \Bigl\{\check g_L^{(0)}(\epsilon)\\
    &+\alpha\bigl[
    \check g_2^{(1)}(\epsilon)e^{-2i\omega t}
    +\check g_{-2}^{(1)}(\epsilon)e^{2i\omega t}
    \bigr]\Bigr\}.
\end{aligned}
\label{eq:green-first-order}
\end{equation}
The components $\check g_{\pm2}^{(1)}$ describe the leading dynamical response at twice the driving frequency and contain both the direct electromagnetic response and the contribution associated with the driven amplitude mode. 

At second order in $\alpha$, nonlinear mixing of the first-order harmonics generates a static frequency dependent contribution as well as higher harmonics. Thus, one obtains

\begin{equation}
\begin{aligned}
    \check g_L(t,t')\simeq{}&
    \int_{-\infty}^{+\infty}\frac{d\epsilon}{2\pi\hbar}\,
    e^{-i\epsilon(t-t')/\hbar}
    \Bigl\{\check g_L^{(0)}(\epsilon)\\
    &+\alpha\bigl[\check g_2^{(1)}e^{-2i\omega t}
       +\check g_{-2}^{(1)}e^{2i\omega t}\bigr]\\
    &+\alpha^2\bigl[\delta\check g_0^{(2)}
       +\check g_4^{(2)}e^{-4i\omega t}
       +\check g_{-4}^{(2)}e^{4i\omega t}\bigr]\Bigr\}.
\end{aligned}
\label{eq:green-second-order}
\end{equation}
Substituting the Green's function of the driven left superconductor and the equilibrium Green's function of the right superconductor into Eq.~(\ref{Circuit_theory_thermalcurrent}), the thermal current at leading order in the dynamical response takes the form
\begin{equation}
    \dot Q(t)
    =
    \dot Q_{\mathrm{MG}}
    +
    \dot Q_2^{(1)}e^{-2i\omega t}
    +
    \left[\dot Q_2^{(1)}\right]^*e^{2i\omega t}
    +
    O(\alpha^2).
    \label{eq:heat-current-first-order}
\end{equation}
The thermal-current harmonics include their respective factors of
$\alpha$ and $\alpha^2$. Here, $\dot Q_{\mathrm{MG}}$ is the Maki--Griffin thermal current
\cite{maki1965entropy} that we discuss in Appendix~\ref{app:maki-griffin}. 

At second order, the thermal current reads
\begin{equation}
\begin{aligned}
    \dot Q(t)={}&\dot Q_{\mathrm{MG}}+\dot Q_0^{(2)}
    +\dot Q_2^{(1)}e^{-2i\omega t}
    +[\dot Q_2^{(1)}]^*e^{2i\omega t}
    \\
    &+\dot Q_4^{(2)}e^{-4i\omega t}
    +[\dot Q_4^{(2)}]^*e^{4i\omega t}
    +O(\alpha^3).
    \label{eq:heat-current-second-order}
\end{aligned}
\end{equation}
The second-order DC contribution $\dot Q_0^{(2)}$ contains direct electromagnetic, mixed field--Higgs, and purely Higgs contributions. The terms involving the Higgs mode are resonantly enhanced near $\hbar\omega=\Delta_L$.

The AC thermal response is dominated by the first-order term in
$\alpha$, given by Eq.~\eqref{eq:heat-current-first-order}. Such an
oscillating thermal signal is, in principle, measurable, although its
detection requires additional experimental care and may be more
demanding than a DC thermal measurement. We therefore also consider the thermal current averaged
over a drive period, whose DC contribution can be detected
using state-of-the-art thermometric techniques~\cite{BrunoThermalProbe2026,feshchenko2015thermometry,karimi2024bolometric,Zgirski2018Nanosecond}. Defining the driving period as
$\mathcal T=2\pi/\omega$, the average thermal current is
\begin{equation}
    \overline{\dot Q}
    =
    \frac{1}{\mathcal T}
    \int_0^{\mathcal T}dt\,\dot Q(t).
    \label{eq:heat-current-period-average}
\end{equation}
Since
\begin{equation}
    \frac{1}{\mathcal T}
    \int_0^{\mathcal T}dt\,
    e^{-in\omega t}
    =
    \delta_{n,0},
\end{equation}
all explicitly oscillating harmonics vanish after the time average,
yielding
\begin{equation}
    \overline{\dot Q}
    =
    \dot Q_{\mathrm{MG}}
    +
    \dot Q_0^{(2)}
    +
    O(\alpha^3).
    \label{eq:average-heat-current-general}
\end{equation}
The first term represents the usual Maki--Griffin contribution. The second term is the drive-induced DC response,
including the resonantly enhanced contribution associated with the
superconducting Higgs mode.

\section{AC thermal response}
\label{sec3:thermal-properties}

\begin{figure*}[t]
    \centering
    \includegraphics[width=0.85\textwidth]{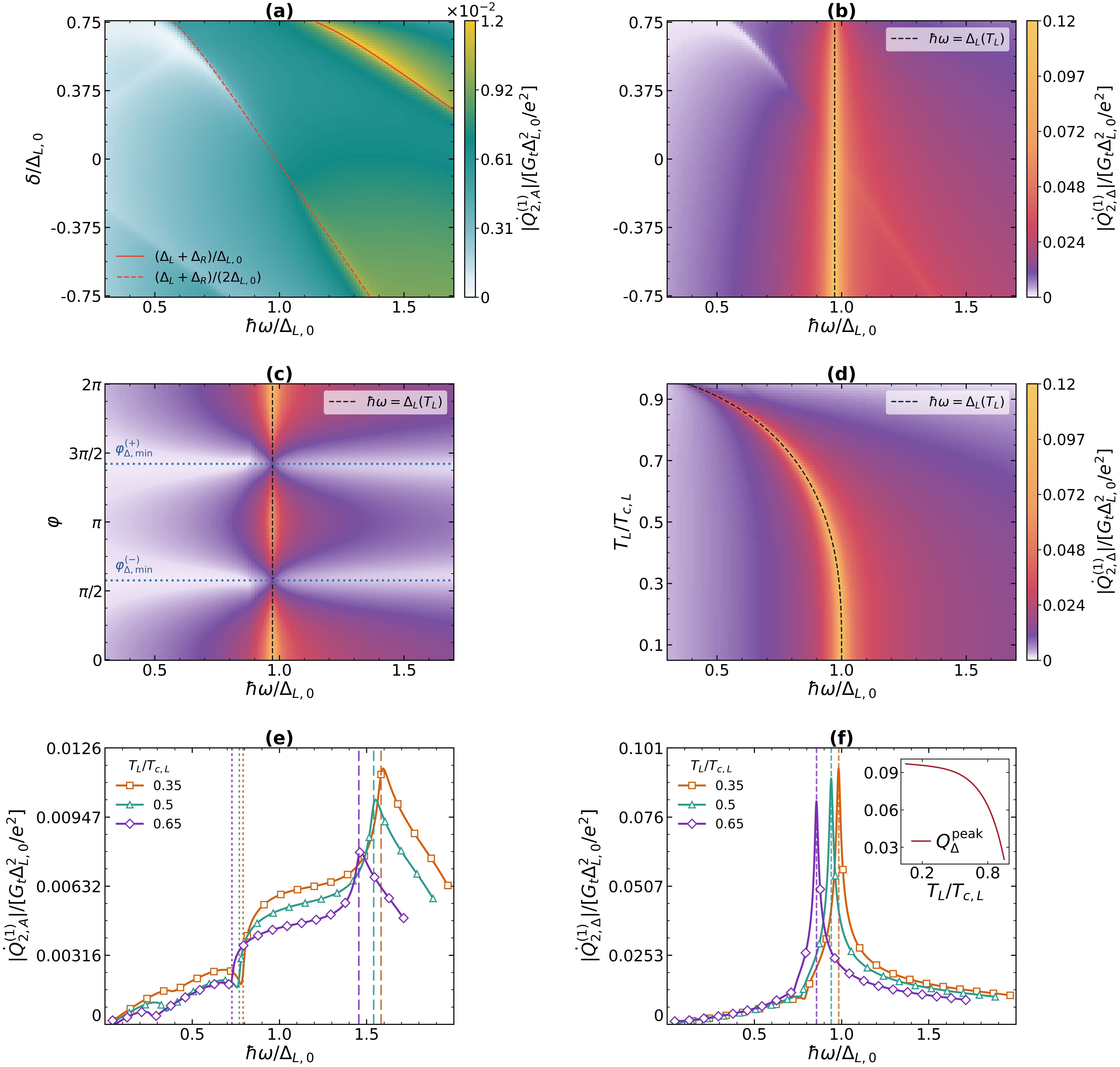}
    \caption{First-order AC thermal response of the irradiated SIS junction
at $\alpha=0.04$ and
$\gamma_L/\Delta_L(T_L)=\gamma_R/\Delta_L(T_L)=0.01$.
(a,b) Magnitudes of the direct electromagnetic contribution
$|\dot Q_{2,A}^{(1)}|$ and the Higgs contribution
$|\dot Q_{2,\Delta}^{(1)}|$, respectively, as functions of the
driving frequency and gap asymmetry.
The solid and dashed red curves in (a) mark
$\hbar\omega=\Delta_L+\Delta_R$ and
$2\hbar\omega=\Delta_L+\Delta_R$, respectively.
The vertical dashed line in (b) marks the Higgs resonance
$\hbar\omega=\Delta_L(T_L)$.
(c) Phase dependence of $|\dot Q_{2,\Delta}^{(1)}|$ at
$\delta/\Delta_{L,0}=0.2$. The horizontal dotted lines indicate
the two minima of Eq.~\eqref{phase minima}, evaluated at resonance.
Panels (a)--(c) use $T_L/T_{c,L}=0.4$ and $T_R/T_{c,L}=0.2$.
(d) Frequency and temperature dependence of
$|\dot Q_{2,\Delta}^{(1)}|$ with $T_L$ varied at fixed
$T_R/T_{c,L}=0.05$ and $\delta/\Delta_{L,0}=0.2$.
The dashed curve traces the Higgs resonance.
(e,f) Frequency dependence of $|\dot Q_{2,A}^{(1)}|$ and
$|\dot Q_{2,\Delta}^{(1)}|$, respectively, for
$T_L/T_{c,L}=0.35$, $0.50$, and $0.65$, with
$T_R/T_{c,L}=0.10$ and $\delta/\Delta_{L,0}=0.40$.
In (e), the dotted and dashed vertical lines mark
$2\hbar\omega=\Delta_L+\Delta_R$ and
$\hbar\omega=\Delta_L+\Delta_R$, respectively.
In (f), the vertical lines mark $\hbar\omega=\Delta_L(T_L)$.
In both panels, the colors of the vertical lines identify the
corresponding temperatures. The inset of (f) shows the resonant
value of $|\dot Q_{2,\Delta}^{(1)}|$ as a function of $T_L/T_{c,L}$,
with the remaining parameters fixed to those of the main panel.}
    \label{fig:2}
\end{figure*}
We first investigate the AC thermal response at first order in $\alpha$. The coefficient of the $2\omega$
harmonic in Eq.~\eqref{eq:heat-current-first-order} can be written
as
\begin{equation}
    \dot Q_2^{(1)}
    =
    \dot Q_{2,A}^{(1)}
    +
    \dot Q_{2,\Delta}^{(1)}.
    \label{eq:first-order-field-higgs}
\end{equation}
The term $\dot Q_{2,A}^{(1)}$ is the direct electromagnetic
contribution. It is obtained by setting $\Delta_2=0$ in the driven Green's function and is proportional to $W_A$. The Higgs contribution $\dot Q_{2,\Delta}^{(1)}$ is proportional to the gap harmonic $\Delta_2$. Since
$\Delta_2/\Delta_L=O(\alpha)$, this contribution is also of first
order in $\alpha$. The time-dependent thermal current is therefore
\begin{equation}
\begin{split}
    \dot Q(t,\varphi)={}&\dot Q_{\rm MG}(\varphi)
    +2\sum_{i=A,\Delta}\operatorname{Re}
    \!\left[
       \dot Q_{2,i}^{(1)}(\varphi)e^{-2i\omega t}
    \right].
\end{split}
\label{eq:heat-current-first-order-decomp}
\end{equation}
Both contributions exhibit the phase dependence characteristic of the Maki--Griffin current,
\begin{equation}
    \dot Q_{2,i}^{(1)}(\varphi)
    =\dot Q_{2,i,{\rm qp}}^{(1)}
    -\dot Q_{2,i,{\rm int}}^{(1)}\cos\varphi
    \qquad \text{with }i=A,\Delta,
    \label{eq:first-order-mg-decomposition}
\end{equation}
where $\dot Q_{2,i,{\rm qp}}^{(1)}$ accounts for the contribution of the quasiparticles, while $\dot Q_{2,i,{\rm int}}^{(1)}\cos\varphi$ is the phase-dependent interference term.
The explicit expressions of the quasiparticle and interference coefficients are given in
Appendix~\ref{app:first-order-current}.

Figure~\ref{fig:2} shows the dependence of the two contributions on the driving frequency, gap asymmetry, superconducting phase difference, and temperature.
We first consider the direct electromagnetic contribution
$\dot Q_{2,A}^{(1)}$, shown in Fig.~\ref{fig:2}(a).
This contribution describes the response to the applied field
with the superconducting gap held at its equilibrium value.
It therefore allows us to identify the spectral features
that arise independently of the Higgs response.
The field nevertheless modifies the quasiparticle spectral
functions through photon-assisted processes
\cite{Semenov2016Coherent,Derendorf2024Nonlinear}.

The resulting structures reflect the excitation spectra of both electrodes.
In a BCS superconductor with superconducting gap
$\Delta=\Delta(T)$, the quasiparticle density of states
$N(E)$ is strongly suppressed in the energy interval
$-\Delta<E<\Delta$ and exhibits pronounced coherence peaks.
The tunneling current depends on the spectral functions
of both electrodes, together with the occupations of
the initial and final states.
Its response can therefore change rapidly when the
energy exchanged with the field connects regions
near the gap edges of the two superconductors.
In the direct-field response, the spectral functions are
evaluated at energies separated by $\hbar\omega$ and
$2\hbar\omega$, as shown in
Appendix~\ref{app:first-order-current}.
These energy shifts can connect the negative gap edge
of one electrode to the positive gap edge of the other.
The energy separation between these edges is
$\Delta_L+\Delta_R$, giving the conditions
\begin{equation}
    2\hbar\omega=\Delta_L+\Delta_R,
    \qquad
    \hbar\omega=\Delta_L+\Delta_R.
    \label{eq:field-spectral-matching}
\end{equation}
The dashed and solid red curves in Fig.~\ref{fig:2}(a)
mark these two conditions, respectively.
Varying the gap asymmetry $\delta$ changes $\Delta_R$
and hence the energy separation between the relevant
gap edges.
The corresponding frequencies therefore move across
the map, accounting for the dispersing spectral structures.
The conditions in Eq.~\mbox{\eqref{eq:field-spectral-matching}}
identify where such structures can occur.
Their strength and shape also depend on the quasiparticle
occupations and on the relative weights of the
quasiparticle and phase-dependent interference
contributions to the current.
They therefore need not appear as simple positive peaks.
These structures are already present in the direct-field
contribution, without an oscillating gap.

By contrast, the Higgs contribution $\dot Q_{2,\Delta}^{(1)}$,
shown in Fig.~\ref{fig:2}(b), develops a prominent peak near
\mbox{$\hbar\omega=\Delta_L(T_L)$}.
The enhancement originates from the coherent oscillation
of the superconducting order-parameter amplitude,
which is driven at twice the irradiation frequency.
When \mbox{$2\hbar\omega$} approaches the characteristic
Higgs energy \mbox{$2\Delta_L(T_L)$}, the gap oscillation
is resonantly enhanced and produces a strong response
in the thermal current.
A characteristic feature of Fig.~\mbox{\ref{fig:2}}(b)
is that the resonance position remains essentially
unchanged as the gap asymmetry is varied.
Changing \mbox{$\delta$} modifies the gap of the right electrode,
whereas the Higgs resonance is determined by the gap
of the irradiated left electrode.

Another important aspect of the Higgs-induced thermal
response is its dependence on the superconducting
phase difference.
As shown in Fig.~\ref{fig:2}(c), varying $\varphi$
can strongly modify the amplitude of the resonant
thermal current.
This behavior represents the AC counterpart of the
Maki--Griffin effect: although the Higgs mode describes
oscillations of the order-parameter amplitude, its
contribution to transport remains sensitive to the
phase difference between the two superconductors.
According to Eq.~\eqref{eq:first-order-mg-decomposition},
the Higgs contribution contains a phase-independent
quasiparticle term and an interference term proportional
to $\cos\varphi$.
Changing $\varphi$ modifies the latter contribution
and hence the degree of cancellation between the two terms.
Since their coefficients are generally complex, the
squared amplitude of the thermal response is
\begin{equation}
\begin{split}
    \left|\dot Q_{2,\Delta}^{(1)}(\varphi)\right|^2
    ={}&
    \left|\dot Q_{2,\Delta,\mathrm{qp}}^{(1)}\right|^2
    +
    \left|\dot Q_{2,\Delta,\mathrm{int}}^{(1)}\right|^2
    \cos^2\varphi
    \\
    &-
    2\,\mathrm{Re}\!\left[
    \dot Q_{2,\Delta,\mathrm{qp}}^{(1)}
    \left(\dot Q_{2,\Delta,\mathrm{int}}^{(1)}\right)^*
    \right]\cos\varphi .
\end{split}
\end{equation}
At a fixed driving frequency, minimizing this expression
with respect to the phase gives
\begin{equation}
\begin{aligned}
    \varphi_{\Delta,\min}^{(-)}
    &=
    \arccos\!\left(
    \frac{
    \mathrm{Re}\!\left[
    \dot Q_{2,\Delta,\mathrm{qp}}^{(1)}
    \left(\dot Q_{2,\Delta,\mathrm{int}}^{(1)}\right)^*
    \right]
    }{
    \left|\dot Q_{2,\Delta,\mathrm{int}}^{(1)}\right|^2
    }
    \right),
    \\
    \varphi_{\Delta,\min}^{(+)}
    &=
    2\pi-\varphi_{\Delta,\min}^{(-)} ,
\end{aligned}
\label{phase minima}
\end{equation}
provided that the interference coefficient is nonzero
and the argument of the arccosine lies in $[-1,1]$.
If the argument lies outside this interval, the minimum
occurs at $\varphi=0$ or $\pi$.
\begin{figure*}[t]
    \centering
    \includegraphics[width=\textwidth]
    {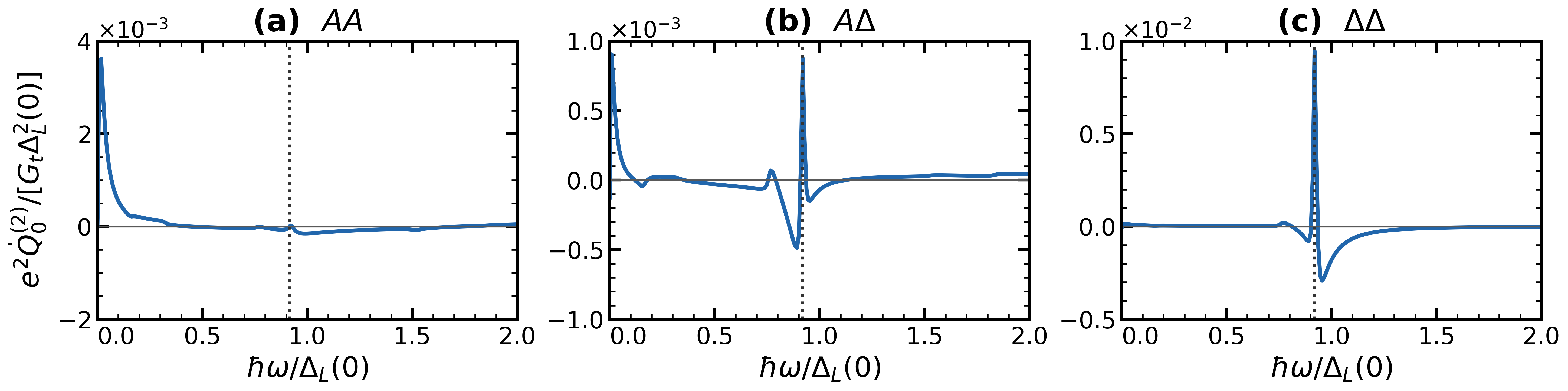}
    \caption{Second-order DC thermal response of the
irradiated SIS junction, decomposed into
(a) the direct electromagnetic contribution,
$\dot Q_{0,AA}^{(2)}$,
(b) the mixed field--Higgs contribution,
$\dot Q_{0,A\Delta}^{(2)}$, and
(c) the purely Higgs contribution,
$\dot Q_{0,\Delta\Delta}^{(2)}$.
The parameters are $\delta/\Delta_{L,0}=0.4$,
$T_L/T_{c,L}=0.55$, $T_R/T_{c,L}=0.05$,
$\varphi=0$, $\alpha=0.04$, and
$\gamma_L/\Delta_L(T_L)=\gamma_R/\Delta_L(T_L)=0.01$.
The vertical dotted line marks the Higgs resonance,
$\hbar\omega=\Delta_L(T_L)$.
Frequencies and thermal currents are in units of $\Delta_{L,0}/\hbar$ and $G_t\Delta_{L,0}^2/e^2$, respectively.}
    \label{fig:3}
\end{figure*}
The horizontal dotted lines in Fig.~\ref{fig:2}(c)
show these phase minima evaluated at the Higgs resonance,
$\hbar\omega=\Delta_L(T_L)$.
They agree with the minima of the numerical response.
At these phase differences, destructive interference
strongly suppresses the thermal-current amplitude.

We finally investigate the role of temperature,
which provides an additional means of controlling
the resonant response.
Figure~\ref{fig:2}(d) shows the Higgs contribution
as a function of the driving frequency and the
temperature $T_L$ of the irradiated electrode,
while the temperature of the right electrode is
kept fixed.
As $T_L$ increases, the equilibrium superconducting
gap $\Delta_L(T_L)$ decreases, and the Higgs resonance
consequently shifts towards lower driving frequencies.
The resonant structure follows
$\hbar\omega=\Delta_L(T_L)$, indicated by the dashed curve.
The different temperature dependences of the direct
electromagnetic and Higgs contributions are further
illustrated by the frequency cuts in
Figs.~\ref{fig:2}(e) and \ref{fig:2}(f).
For the direct electromagnetic contribution,
shown in Fig.~\ref{fig:2}(e), changing $T_L$ modifies
the left-electrode gap and therefore the relative
positions of the coherence peaks of the two superconductors.
The characteristic spectral features consequently move
with the conditions in
Eq.~\eqref{eq:field-spectral-matching},
indicated by the vertical dotted and dashed lines
for each temperature.
Their amplitudes are also affected by the
temperature-dependent quasiparticle populations.
Figure~\ref{fig:2}(f) confirms the shift of the Higgs resonance towards lower frequencies as $T_L$ increases.
Its amplitude also decreases over the temperature range
shown, as highlighted in the inset.
The comparison between the two contributions reveals
their different physical origins.
The direct electromagnetic response contains structures
associated with photon-assisted tunneling between
the spectra of the two electrodes.
Their positions therefore depend on both superconducting
gaps.
The Higgs contribution instead exhibits a prominent
collective resonance whose characteristic energy is
set by the gap of the irradiated superconductor,
while its magnitude also depends on transport
through the junction.
The first-order AC response can in principle be detected by a measurement sensitive to $2\omega$. The oscillating terms in Eq.~\eqref{eq:heat-current-first-order-decomp} vanish upon averaging over a drive period, motivating the study of the DC response in the following section.

\section{DC thermal response}
\label{sec4}

As discussed in Sec.~\ref{sec2:model-methods}, the second-order thermal response contains a frequency-dependent DC contribution, $\dot Q_0^{(2)}$, whose explicit expression is derived in Appendix~\ref{app:second-order-static}. We separate this contribution into three terms,
\begin{equation}
    \dot Q_0^{(2)}
    =
    \dot Q_{0,AA}^{(2)}
    +
    \dot Q_{0,A\Delta}^{(2)}
    +
    \dot Q_{0,\Delta\Delta}^{(2)}.
    \label{eq:second-order-three-components}
\end{equation}
The three terms respectively describe the direct
electromagnetic response, the mixed field--Higgs response, and
the purely Higgs-induced contribution.

The direct contribution $\dot Q_{0,AA}^{(2)}$ is
quadratic in $W_A$ and is obtained by setting $\Delta_2=0$.
As shown in Fig.~\ref{fig:3}(a), this term is largest
in the low-frequency regime, while remaining small
around the Higgs condition,
$\hbar\omega=\Delta_L(T_L)$.
The low-frequency enhancement originates from products of the direct electromagnetic corrections to the quasiparticle spectral functions.
A finer frequency scan resolves a maximum at a small
but finite frequency, whose position depends on the
Dynes broadening, followed by a decrease towards
$\omega=0$.
The mixed contribution $\dot Q_{0,A\Delta}^{(2)}$
arises from the interference between the direct
electromagnetic correction and the Green's-function
correction induced by the oscillating order parameter.
It is bilinear in $W_A$ and the gap harmonic $\Delta_2$, with products involving its complex conjugate.
Figure~\ref{fig:3}(b) displays a pronounced dispersive
profile near the Higgs resonance: the contribution
changes sign below the resonance, reaches a sharp
positive maximum close to $\hbar\omega=\Delta_L(T_L)$,
and becomes negative immediately above it.
Consequently, the mixed channel can either enhance
or suppress the thermal current,
depending on the driving frequency.
The purely Higgs contribution $\dot Q_{0,\Delta\Delta}^{(2)}$ is proportional to $|\Delta_2|^2$.
As shown in Fig.~\ref{fig:3}(c), it provides the clearest signature of the amplitude mode:
a sharp positive peak appears at
$\hbar\omega=\Delta_L(T_L)$, followed by a negative
correction on the high-frequency side.

The comparison between the three panels shows that
the resonant DC response is predominantly
generated by the order-parameter dynamics.
At resonance, the purely Higgs contribution is
approximately one order of magnitude larger than
the mixed term and more than two orders of magnitude
larger than the direct contribution for the parameters
of Fig.~\ref{fig:3}.
Away from resonance, the Higgs enhancement is lost
and the three contributions become more comparable.

\begin{figure*}[t]
    \centering
    \includegraphics[width=0.8\textwidth]
    {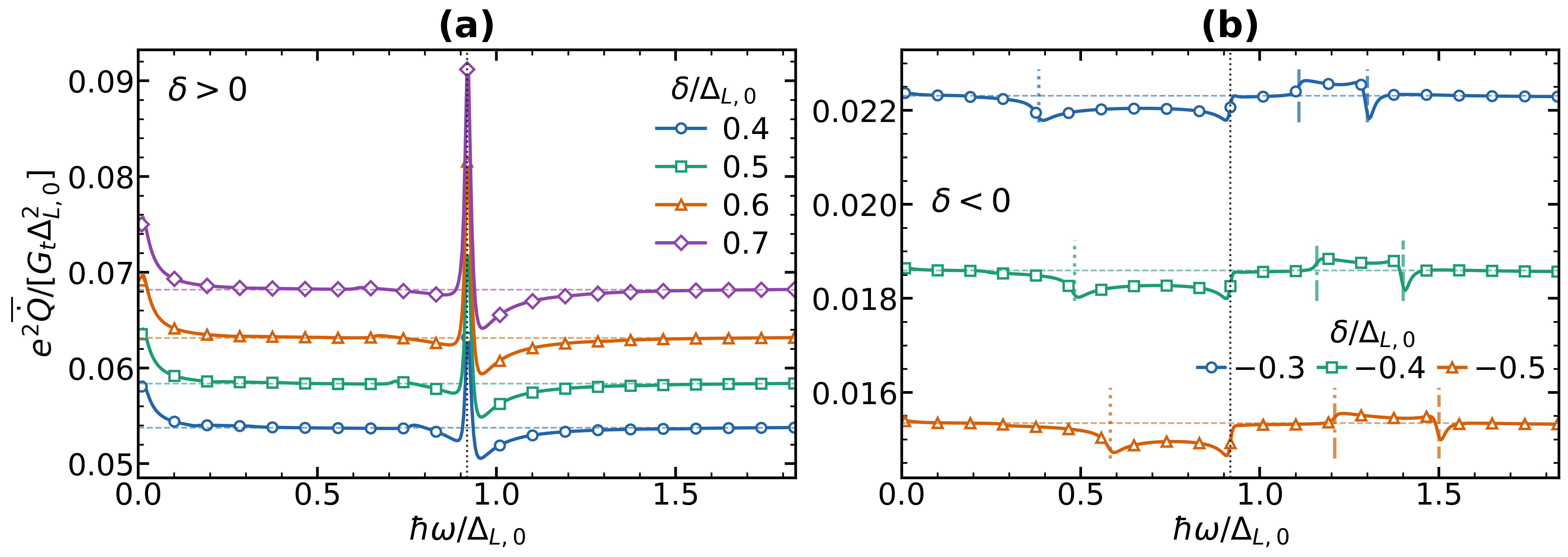}
    \caption{Thermal current averaged over a drive period,
$\overline{\dot Q}=\dot Q_{\mathrm{MG}}+\dot Q_0^{(2)}$,
as a function of the driving frequency for
(a) positive gap asymmetry,
$\delta/\Delta_{L,0}=0.4$, $0.5$, $0.6$, and $0.7$,
and (b) negative gap asymmetry,
$\delta/\Delta_{L,0}=-0.3$, $-0.4$, and $-0.5$.
The horizontal dashed lines indicate the corresponding Maki--Griffin currents.
The black vertical dotted line marks the Higgs resonance,
$\hbar\omega=\Delta_L(T_L)$.
In (b), the short colored vertical markers identify
$\hbar\omega=|\Delta_R-\Delta_L|$ (dotted),
$2\hbar\omega=\Delta_L+\Delta_R$ (dash-dotted), and
$\hbar\omega=\Delta_R$ (dashed), with colors matching
the corresponding curves.
The remaining parameters are
$T_L/T_{c,L}=0.55$, $T_R/T_{c,L}=0.05$,
$\varphi=0$, $\alpha=0.04$, and
$\gamma_L/\Delta_L(T_L)=\gamma_R/\Delta_L(T_L)=0.01$.
The frequency and current units are $\Delta_{L,0}/\hbar$ and $G_t\Delta_{L,0}^2/e^2$, respectively.}
    \label{fig:4}
\end{figure*}

Having identified the origin of the second-order
correction, we now consider its effect on the total
thermal current averaged over a drive period,
given by Eq.~\eqref{eq:average-heat-current-general}.
Figure~\ref{fig:4} compares junctions with positive
and negative zero-temperature gap asymmetry.
Since only the left electrode is irradiated, changing the sign of $\delta$ modifies the overlap of its driven spectrum with the equilibrium BCS spectrum of the right electrode.

For $\delta>0$, the irradiated left electrode has
the larger zero-temperature gap.
As shown in Fig.~\ref{fig:4}(a), the thermal current
exhibits a sharp maximum at the Higgs condition
$\hbar\omega=\Delta_L(T_L)$.
The enhancement relative to the corresponding
Maki--Griffin value increases systematically
with gap asymmetry, from approximately $18\%$
for $\delta/\Delta_{L,0}=0.4$ to approximately
$34\%$ for $\delta/\Delta_{L,0}=0.7$.
The decomposition in Fig.~\ref{fig:3} identifies
the purely Higgs contribution as the main source
of the resonant enhancement for the parameters shown.
Immediately above the resonance, the second-order
correction changes sign and the thermal current
falls below its Maki--Griffin value.
The driven amplitude mode can thus either enhance
or suppress thermal transport, depending on which
side of the resonance is probed.
At higher frequencies, the second-order corrections
progressively decrease and the thermal current
approaches its value in the absence of irradiation.
The weaker enhancement at low frequencies is instead
consistent with the direct electromagnetic contribution
identified in Fig.~\ref{fig:3}(a).
A qualitatively different behavior is found for
$\delta<0$, as shown in Fig.~\ref{fig:4}(b).
In this regime, the irradiated left electrode has
the smaller gap, so that
$\Delta_R(T_R)>\Delta_L(T_L)$.
Although the order parameter of the left electrode
remains resonantly driven at
$\hbar\omega=\Delta_L(T_L)$, the corresponding feature
in the thermal current is considerably weaker than
for positive asymmetry.
The resonant gap oscillation is still present, but its contribution to the thermal current is reduced by the less favorable spectral overlap between the electrodes.

Panel (b) displays additional structures associated
with the alignment of the drive-shifted BCS coherence
edges.
Their characteristic frequencies are indicated by
the short colored vertical markers.
The low-frequency minimum lies near
$\hbar\omega=|\Delta_R(T_R)-\Delta_L(T_L)|$,
where the driving energy matches the difference
between the two finite-temperature gaps.
The condition
$2\hbar\omega=\Delta_L(T_L)+\Delta_R(T_R)$
marks the half-sum-gap spectral matching and
the beginning of the broad structure above
the Higgs resonance.
The sharper minimum on its high-frequency side
lies near $\hbar\omega=\Delta_R(T_R)$.
These latter two conditions delimit the asymmetric
peak--dip structure.
The resulting peak--dip profile is reminiscent of a Fano line shape and reflects the alignment of the drive-modified and equilibrium BCS coherence edges. Its frequency therefore depends on both superconducting gaps.
As $\delta$ becomes more negative, the
finite-temperature gap mismatch
$\Delta_R(T_R)-\Delta_L(T_L)$ increases.
Both the half-sum-gap condition and the minimum
associated with $\hbar\omega=\Delta_R(T_R)$
consequently shift towards higher frequencies
and move progressively farther apart.
This accounts for the displacement and broadening
of the peak--dip structure in Fig.~\ref{fig:4}(b).
The sign and magnitude of the gap asymmetry thus control the spectral conditions and amplitude of the Higgs-induced thermal response.

\begin{figure}[!htbp]
    \centering
    \includegraphics[width=0.4\textwidth]{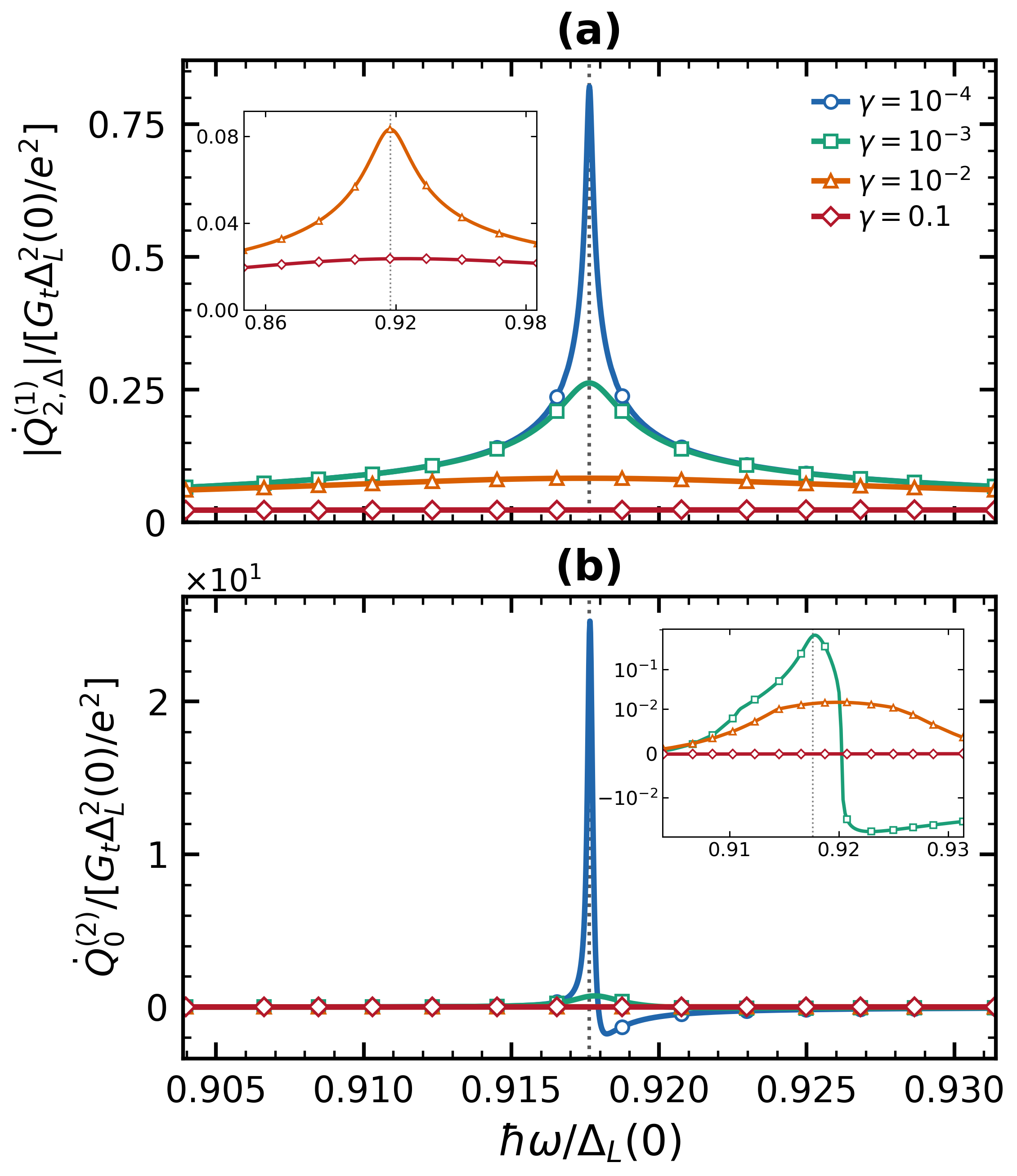}
    \caption{
Frequency dependence of (a) the first-order Higgs contribution,
$|\dot Q_{2,\Delta}^{(1)}|$, and
(b) the second-order DC thermal current, $\dot Q_0^{(2)}$, for
$\gamma_L/\Delta_L(T_L)=\gamma_R/\Delta_L(T_L)=\gamma$,
with $\gamma=10^{-4}$, $10^{-3}$, $10^{-2}$, and $0.1$.
The vertical dotted line marks the Higgs resonance,
$\hbar\omega=\Delta_L(T_L)$.
The insets resolve the weaker curves near the resonance.
The remaining parameters are
$\delta/\Delta_{L,0}=0.5$,
$T_L/T_{c,L}=0.55$, $T_R/T_{c,L}=0.05$,
$\varphi=0$, and $\alpha=0.04$. The legend in panel (a) refers to both panels.
}
    \label{fig:5}
\end{figure}

We finally examine the sensitivity of these signatures
to the Dynes broadening, which phenomenologically
accounts for the finite width of the quasiparticle
spectral features.
In Al-based tunnel devices, effective Dynes parameters can vary widely. Values of order $10^{-3}$ have been inferred from NIS thermometry~\cite{Karimi2022NIS}, and a bound below $1.6\times10^{-7}$ was reported for a shielded Al/Cu/Al single-electron transistor~\cite{Saira2012Quasiparticles}. Environment-assisted tunneling can also produce a Dynes-like tunneling density of states~\cite{Pekola2010Environment}. The larger broadenings explored here illustrate the sensitivity of the response to spectral smearing.
Figure~\ref{fig:5} compares the first-order Higgs
contribution and the second-order DC correction for increasing
$\gamma=\gamma_L/\Delta_L(T_L)=\gamma_R/\Delta_L(T_L)$.
Increasing $\gamma$ rounds the superconducting
coherence peaks and reduces the resonant enhancement
of the gap oscillation.
The first-order Higgs response therefore develops
a broader and smaller peak, as shown in panel (a).

The second-order DC response is more sensitive
to this broadening.
Its positive resonant peak decreases sharply as $\gamma$
increases from $10^{-4}$ to $10^{-3}$.
The peak is further suppressed at $\gamma=10^{-2}$ and is barely resolved at $\gamma=0.1$, as shown in the inset of panel (b).
This stronger dependence reflects the quadratic
dependence of the purely Higgs contribution
on $\Delta_2$, together with changes in the
spectral weights entering the current.
To assess the validity of the perturbative expansion near resonance,
we evaluate $|\Delta_2|/\Delta_L$ at $\hbar\omega=\Delta_L(T_L)$
using the parameters of Fig.~\ref{fig:5}.
For $\alpha=0.04$, this ratio is approximately $1.17$, $0.37$,
$0.12$, and $0.040$ for $\gamma=10^{-4}$, $10^{-3}$, $10^{-2}$,
and $0.1$, respectively.
At $\gamma=10^{-4}$, the gap harmonic is comparable to the
equilibrium gap, placing the resonant response outside the regime
where the expansion is quantitatively controlled, while at $\gamma=10^{-2}$, the gap harmonic is about $12\%$ of the
equilibrium gap.

\section{Conclusion}
\label{sec5:conclusion}

In this work, we have investigated the thermal signatures
of the superconducting Higgs mode in an asymmetric SIS
Josephson junction subjected to terahertz irradiation,
in the presence of a temperature bias and at zero voltage.
Using a perturbative Keldysh--Usadel approach, we have
characterized both the AC and DC thermal responses of the
junction, establishing coherent thermal transport as a
complementary probe of the superconducting amplitude mode.

At first order in the irradiation strength, the thermal
current acquires an oscillating component at twice the
driving frequency, which retains the Maki--Griffin
decomposition into phase-independent quasiparticle and
phase-coherent interference contributions.
The Higgs contribution is resonantly enhanced at
$\hbar\omega=\Delta_L(T_L)$, and its amplitude can be
controlled through the superconducting phase difference
and gap asymmetry.
The experimental detection of this oscillating thermal
current requires access to the high-frequency dynamics
of the junction.

At second order in the irradiation strength, the thermal
response acquires a DC component that survives averaging
over a drive period. Near the Higgs resonance, this
response is dominated by the contribution quadratic in
the gap-oscillation amplitude.
Gap asymmetry plays a crucial role in determining its
spectral features. When the irradiated electrode has the
larger gap, the Higgs resonance produces a pronounced
enhancement of the thermal current. When it has the
smaller gap, the resonant feature is reduced and additional
structures emerge from the alignment of the drive-shifted
BCS coherence edges.

The DC thermal response is particularly appealing from
an experimental perspective, as it can be accessed using
established low-temperature thermometric techniques
~\cite{giazotto2006opportunities,feshchenko2015thermometry,
giazotto2012josephson,karimi2024bolometric,Zgirski2018Nanosecond,Gumus2023PhaseSlip}.
By scanning the driving frequency or the temperature of
the irradiated electrode, the Higgs resonance could be
probed through the resulting variation of the electronic
temperature.
Building on the thermal characterization developed here,
in our companion work~\cite{BrunoThermalProbe2026} we
propose a thermometric protocol for detecting the Higgs
mode based on the coupled thermal evolution of both
superconducting electrodes.

\begin{acknowledgments}
    R.C. acknowledges support by the PNRR MUR
    Project No. PE0000023 “National Quantum Science and
    Technology Institute” (NQSTI), through the cascade funding
    projects TOPQIN and SPUNTO.
\end{acknowledgments}

\section*{Data Availability}
The data supporting this article are available upon reasonable request.

\appendix

\section{Nonirradiated junction: Maki--Griffin thermal current}
\label{app:maki-griffin}

\begin{figure*}[t]
    \centering
    \begin{minipage}[b]{\textwidth}
        \centering
        \includegraphics[width=\textwidth]{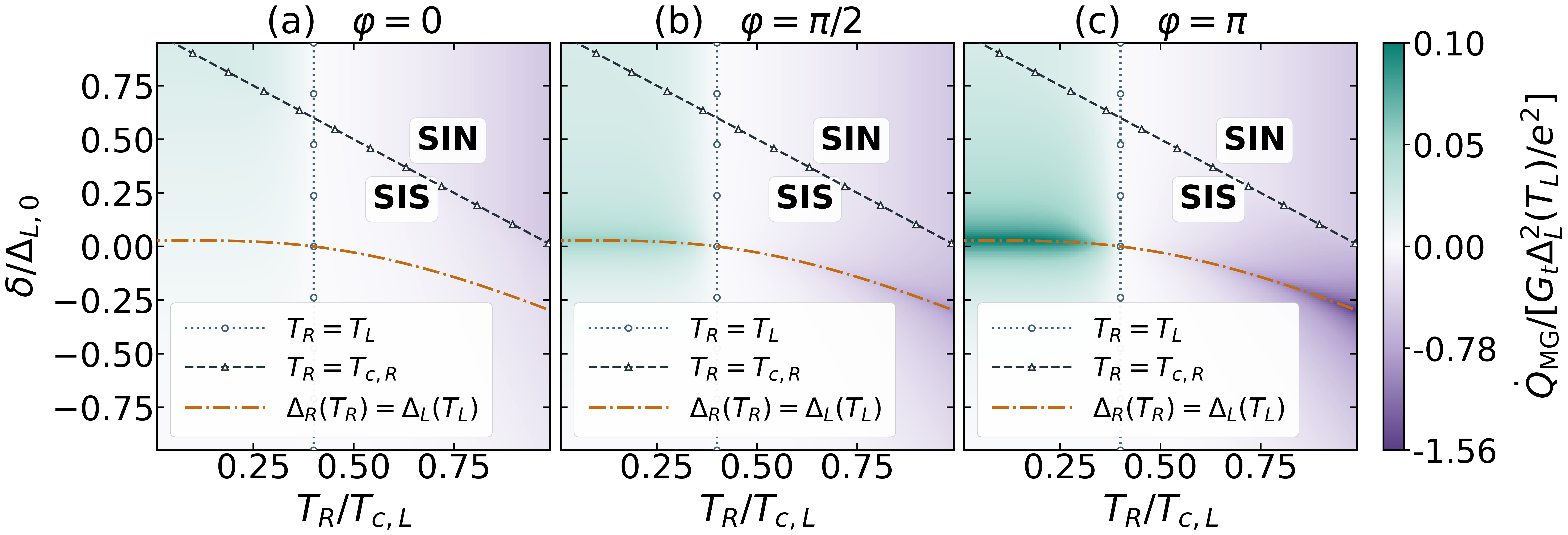}
    \end{minipage}
    \caption{Normalized Maki--Griffin thermal current as a function of the reduced
temperature $T_R/T_{c,L}$ and gap asymmetry
$\delta/\Delta_{L,0}$ for three values of the superconducting phase
difference: (a) $\varphi=0$, (b) $\varphi=\pi/2$, and
(c) $\varphi=\pi$. The color scale represents
$\dot Q_{\mathrm{MG}}/[G_t\Delta_L^2(T_L)/e^2]$.
The dotted vertical line marks $T_R=T_L$, where the thermal bias
vanishes. The dashed line indicates $T_R=T_{c,R}$ and separates the
SIS and SIN regimes, while the dash-dotted line denotes the condition
$\Delta_R(T_R)=\Delta_L(T_L)$.
}
\label{fig:maki_griffin}
\end{figure*}
We take the thermal current to be positive from the left electrode
$L$ to the right electrode $R$. As in the main text, the
static phase difference is $\varphi=\phi_L-\phi_R$.
The quasiparticle energy $\epsilon$ is measured from the common
electrochemical potential.  At zero voltage bias, the equilibrium
retarded and advanced Green's functions of electrode $j=L,R$ are
\begin{equation}
 \hat g_j^{x}(\epsilon)
 =\frac{(\epsilon\pm i\gamma_j)\hat\tau_3
 +\Delta_j i\hat M_{\phi_j}}
 {s_j^{x}(\epsilon)},
 \qquad x=R,A,
 \label{eq:equilibrium-gf}
\end{equation}
where
\begin{align}
 i\hat M_{\phi_j}
 &=e^{i\phi_j\hat\tau_3}i\hat\tau_2,
 \\
 s_j^R(\epsilon)
 &=\sqrt{(\epsilon+i\gamma_j)^2-\Delta_j^2}.
 \label{eq:s-ra}
\end{align}
The upper (lower) sign refers to the retarded (advanced) function.
The retarded branch satisfies $s_j^R\sim\epsilon+i\gamma_j$ at
large $|\epsilon|$. The advanced branch follows from
\begin{equation}
 s_j^A(\epsilon)=-[s_j^R(\epsilon)]^* .
 \label{eq:branch-condition}
\end{equation}
Here $\Delta_j=\Delta_j(T_j)>0$ is the equilibrium gap amplitude
and $\gamma_j>0$ is a small Dynes broadening.

The equilibrium Keldysh component is
\begin{equation}
\begin{aligned}
 \hat g_j^K(\epsilon)
 &=\left[\hat g_j^R(\epsilon)-\hat g_j^A(\epsilon)\right]h_j(\epsilon),\\
 h_j(\epsilon)&=\tanh\!\left(\frac{\epsilon}{2k_BT_j}\right).
\end{aligned}
\label{eq:equilibrium-keldysh}
\end{equation}
Denote the normal and anomalous coefficients of
$\hat g_j^{R,A}$ by
$n_j^{R,A}=(\epsilon\pm i\gamma_j)/s_j^{R,A}$ and
$f_j^{R,A}=\Delta_j/s_j^{R,A}$. Their spectral differences define
\begin{align}
 N_j(\epsilon)
 &=\frac{n_j^R(\epsilon)-n_j^A(\epsilon)}{2}
 =\operatorname{Re}n_j^R(\epsilon),
 \label{eq:Nj}\\
 M_j(\epsilon)
 &=\frac{f_j^R(\epsilon)-f_j^A(\epsilon)}{2}
 =\operatorname{Re}f_j^R(\epsilon).
 \label{eq:Mj}
\end{align}
With the causal branch in Eq.~\eqref{eq:branch-condition},
$N_j$ is the normalized quasiparticle density of states.

For equilibrium electrodes, the thermal-current formula,
Eq.~\eqref{Circuit_theory_thermalcurrent}, simplifies as follows.
Using Eq.~\eqref{eq:equilibrium-keldysh}, cyclicity of the Nambu
trace gives
\begin{multline}
 \operatorname{Tr}_N
 \left\{[\check g_L,\check g_R]^K\right\}
 =\left[h_R(\epsilon)-h_L(\epsilon)\right]
 \\
 {}\times\operatorname{Tr}_N
 \left\{
 [\hat g_L^R-\hat g_L^A]
 [\hat g_R^R-\hat g_R^A]
 \right\}.
 \label{eq:static-trace-step}
\end{multline}
The identities
\begin{align}
 \operatorname{Tr}_N(\hat\tau_3\hat\tau_3)&=2,
 \\
 \operatorname{Tr}_N
 (i\hat M_{\phi_L}i\hat M_{\phi_R})
 &= -2\cos\varphi
\end{align}
then lead to the Maki--Griffin result
\begin{equation}
 \begin{split}
 \dot Q_{\mathrm{MG}}(\varphi)
 ={}&\dot Q_{\mathrm{qp}}^{(0)}
 -\dot Q_{\mathrm{int}}^{(0)}\cos\varphi,
 \\
 \dot Q_{\mathrm{qp}}^{(0)}
 ={}&\frac{G_t}{2e^2}
 \int_{-\infty}^{\infty}d\epsilon\,\epsilon\,
 N_L(\epsilon)N_R(\epsilon)
 \\
 &\qquad\times
 [h_R(\epsilon)-h_L(\epsilon)],
 \\
 \dot Q_{\mathrm{int}}^{(0)}
 ={}&\frac{G_t}{2e^2}
 \int_{-\infty}^{\infty}d\epsilon\,\epsilon\,
 M_L(\epsilon)M_R(\epsilon)
 \\
 &\qquad\times
 [h_R(\epsilon)-h_L(\epsilon)].
 \end{split}
 \label{eq:maki-griffin}
\end{equation}
Since $h_R-h_L=2[n_F(\epsilon,T_L)-n_F(\epsilon,T_R)]$,
where $n_F$ is the Fermi distribution,
Eq.~\eqref{eq:maki-griffin} can equivalently be written with
prefactor $G_t/e^2$.

Figure~\ref{fig:maki_griffin} illustrates the phase dependence
of Eq.~\eqref{eq:maki-griffin}. The interference term vanishes
when $T_R\geq T_{c,R}$ because $\Delta_R=0$. Within the SIS
region, the strongest structures occur near gap matching, where
the coherence peaks of the two electrodes coincide in energy.

\section{First-order thermal response of the irradiated junction}
\label{app:first-order-current}

We now evaluate the coefficient $\dot Q_2^{(1)}$ of
$e^{-2i\omega t}$ in Eq.~\eqref{eq:heat-current-first-order}.
The current formula, Eq.~\eqref{Circuit_theory_thermalcurrent},
contains a product of two-time Green's functions. In the Fourier
convention of Eq.~\eqref{eq:fourier-green-function}, the
$n=2$ component of the left Green's function has a factor
$e^{-i\epsilon_2 t/\hbar}e^{i\epsilon_0 t'/\hbar}$:
$\epsilon_0$ is associated with its $t'$ argument and
$\epsilon_2$ with its $t$ argument. Their difference is
$\epsilon_2-\epsilon_0=2\hbar\omega$, which produces the
$2\omega$ oscillation when $t'=t$. We therefore use
\begin{equation}
 \epsilon_0=\epsilon,\qquad
 \epsilon_1=\epsilon+\hbar\omega,\qquad
 \epsilon_2=\epsilon+2\hbar\omega.
 \label{eq:energy-convention}
\end{equation}
The remaining energy $\epsilon_1$ is their midpoint. It appears
as the energy weight of this current component: the symmetric
time derivative associated with energy transport acts on the
Fourier factor according to
\begin{equation}
 \frac{i\hbar}{2}(\partial_t-\partial_{t'})
 \left(e^{-i\epsilon_2t/\hbar}e^{i\epsilon_0t'/\hbar}\right)
 =\epsilon_1e^{-i\epsilon_2t/\hbar}e^{i\epsilon_0t'/\hbar}.
 \label{eq:first-order-midpoint-energy}
\end{equation}
Because the right Green's function is diagonal in energy, the
$2\omega$ component of the Keldysh commutator contains one driven
left Green's function and one equilibrium right Green's function.
Extracting the factor $\alpha$, we obtain:
\begin{equation}
\begin{aligned}
 \relax[\check g_L,\check g_R]^{K,(1)}_{\circ,20}
 ={}&\hat g_{L,2}^{R,(1)}\hat g_R^K(\epsilon_0)
 +\hat g_{L,2}^{K,(1)}\hat g_R^A(\epsilon_0)\\
 &-\hat g_R^R(\epsilon_2)\hat g_{L,2}^{K,(1)}
 -\hat g_R^K(\epsilon_2)\hat g_{L,2}^{A,(1)}.
\end{aligned}
\label{eq:keldysh-commutator-20}
\end{equation}
The corresponding coefficient of $e^{-2i\omega t}$ in the thermal
current is
\begin{equation}
 \dot Q_2^{(1)}
 =\frac{\alpha G_t}{16e^2}\int_{-\infty}^{\infty}
 d\epsilon\,\epsilon_1\,
 \operatorname{Tr}_N\!\left\{[\check g_L,\check g_R]^{K,(1)}_{\circ,20}\right\}.
 \label{eq:q2-commutator-projection}
\end{equation}
To evaluate this trace, we separate the response of the left
electrode into a direct contribution from the electromagnetic
field and a contribution from the oscillating gap:
\begin{equation}
 \hat g_{L,2}^{x,(1)}
 =\sum_{i=A,\Delta}\hat g_{L,2,i}^{x,(1)},
 \qquad x=R,A,K,\mathrm{an}.
 \label{eq:field-higgs-decomposition}
\end{equation}
The $A$ term is generated by the quadratic field term in the
Usadel equation; the $\Delta$ term is linear in the self-consistent
gap oscillation $\Delta_2$. With the overall factor $\alpha$
extracted, the field contribution is proportional to $\Delta_L/4$
and the gap contribution to $\Delta_2/\alpha$. In the
Nambu basis used in Appendix~\ref{app:maki-griffin},
\begin{equation}
 \begin{aligned}
 \hat g_{L,2,i}^{x,(1)}(\epsilon_2,\epsilon_0)
 ={}&g_{L,23,i}^{x,(1)}(\epsilon_2,\epsilon_0)\hat\tau_3\\
 &+g_{L,22,i}^{x,(1)}(\epsilon_2,\epsilon_0)
 i\hat M_{\phi_L}.
 \end{aligned}
 \label{eq:g2-nambu-decomposition}
\end{equation}
Here $g_{L,23,i}^{x,(1)}$ and $g_{L,22,i}^{x,(1)}$ multiply the
$\hat\tau_3$ and $i\hat M_{\phi_L}$ matrices, respectively.
For either Nambu component, the Keldysh coefficient is
\begin{equation}
 \begin{aligned}
 g_{L,2m,i}^{K,(1)}(\epsilon_2,\epsilon_0)
 ={}&g_{L,2m,i}^{R,(1)}(\epsilon_2,\epsilon_0)h_L(\epsilon_0)\\
 &-h_L(\epsilon_2)g_{L,2m,i}^{A,(1)}(\epsilon_2,\epsilon_0)\\
 &+g_{L,2m,i}^{\mathrm{an},(1)}(\epsilon_2,\epsilon_0),
 \qquad m=2,3.
 \end{aligned}
 \label{eq:g2-keldysh-decomposition}
\end{equation}
Here $h_L$ is the equilibrium distribution defined in
Eq.~\eqref{eq:equilibrium-keldysh}; the $\mathrm{an}$ term contains
the remaining nonequilibrium Keldysh response. This superscript is
distinct from the $m=2$ Nambu component.
For completeness, the first-order matrices used in the numerical
integrals can be written in the gauge $\phi_L=0$. Define
$G_j^x=\hat g_L^{x}(\epsilon_j)$,
$h_j=h_L(\epsilon_j)$, $s_j^x=s_L^x(\epsilon_j)$,
$J=i\hat\tau_2$, and $\overline G_j^x=\hat\tau_3 G_j^x\hat\tau_3$
for the energy indices $j=0,1,2$ and $x=R,A$.
The equilibrium matrices and spectral denominators are defined in
Appendix~\ref{app:maki-griffin}. With the overall factor $\alpha$
extracted, the retarded and advanced coefficients are
\begin{equation}
\begin{aligned}
\hat g_{L,2,A}^{x,(1)}
 &=\frac{i\Delta_L}{4(s_2^x+s_0^x)}
   \left(\overline G_1^x-G_2^x\overline G_1^x G_0^x\right),\\
\hat g_{L,2,\Delta}^{x,(1)}
 &=\frac{\Delta_2/\alpha}{s_2^x+s_0^x}
   \left(J-G_2^x J G_0^x\right).
\end{aligned}
\label{eq:first-order-ra-kernels}
\end{equation}
The anomalous Keldysh coefficients are
\begin{equation}
\begin{aligned}
\hat g_{L,2,A}^{\mathrm{an},(1)}
 &=\frac{i\Delta_L}{4(s_2^R+s_0^A)}
 \Big[(\overline G_1^R-G_2^R\overline G_1^A G_0^A)(h_2-h_1)\\
 &\qquad+(\overline G_1^R-G_2^R\overline G_1^R G_0^A)(h_1-h_0)\Big],\\
\hat g_{L,2,\Delta}^{\mathrm{an},(1)}
 &=\frac{\Delta_2/\alpha}{s_2^R+s_0^A}
   \left(J-G_2^R J G_0^A\right)(h_2-h_0).
\end{aligned}
\label{eq:first-order-an-kernels}
\end{equation}
For the gap self-consistency equation, let $F_A$ denote the
coefficient of $J$ in the physical Keldysh harmonic
$\alpha\hat g_{L,2,A}^{K,(1)}$, and $F_\Delta$ the coefficient
of $J$ in $\alpha\hat g_{L,2,\Delta}^{K,(1)}/\Delta_2$.
Both are evaluated at $\epsilon_2=\epsilon_1+\hbar\omega$ and
$\epsilon_0=\epsilon_1-\hbar\omega$ using
Eq.~\eqref{eq:g2-keldysh-decomposition}. Projecting
Eq.~\eqref{eq:gap-self-consistency} onto the $2\omega$ harmonic gives
\begin{equation}
\Delta_2(\omega)=
\frac{(\lambda/4)\displaystyle\int_{-E_c}^{E_c}d\epsilon_1\,F_A}
     {1-(\lambda/4)\displaystyle\int_{-E_c}^{E_c}d\epsilon_1\,F_\Delta},
\label{eq:gap-harmonic-solution}
\end{equation}
where $\lambda$ is determined from the equilibrium gap equation.
The result is linear in the field source and includes the feedback of
the gap harmonic through the denominator. The corresponding charge-current
calculation uses the same separation of the driven Green's functions~\cite{vallet2024anderson}.

Taking the Nambu trace in Eq.~\eqref{eq:q2-commutator-projection}
then gives a phase-independent quasiparticle term and a
phase-coherent interference term:
\begin{equation}
 \dot Q_2^{(1)}(\varphi)
 =\sum_{i=A,\Delta}
 \left[
 \dot Q_{2,i,\mathrm{qp}}^{(1)}
 -\dot Q_{2,i,\mathrm{int}}^{(1)}\cos\varphi
 \right].
 \label{eq:q2-decomposition}
\end{equation}
\begin{widetext}
The phase-independent quasiparticle coefficient is
\begin{equation}
\begin{aligned}
\dot Q_{2,i,\mathrm{qp}}^{(1)}
={}&\frac{\alpha G_t}{8e^2}\int_{-\infty}^{\infty}d\epsilon\,\epsilon_1
\Big\{
g_{L,23,i}^{R,(1)}(\epsilon_2,\epsilon_0)
\big[h_R(\epsilon_0)(n_R^R(\epsilon_0)-n_R^A(\epsilon_0))
+h_L(\epsilon_0)n_R^A(\epsilon_0)
-h_L(\epsilon_0)n_R^R(\epsilon_2)\big]
\\
&+g_{L,23,i}^{A,(1)}(\epsilon_2,\epsilon_0)
\big[-h_L(\epsilon_2)n_R^A(\epsilon_0)
+h_L(\epsilon_2)n_R^R(\epsilon_2)
-h_R(\epsilon_2)(n_R^R(\epsilon_2)-n_R^A(\epsilon_2))\big]
\\
&+g_{L,23,i}^{\mathrm{an},(1)}(\epsilon_2,\epsilon_0)
\big[n_R^A(\epsilon_0)-n_R^R(\epsilon_2)\big]
\Big\},\qquad i=A,\Delta .
\end{aligned}
\label{eq:q2-qp-explicit}
\end{equation}

The phase-coherent interference coefficient is
\begin{equation}
\begin{aligned}
\dot Q_{2,i,\mathrm{int}}^{(1)}
={}&\frac{\alpha G_t}{8e^2}\int_{-\infty}^{\infty}d\epsilon\,\epsilon_1
\Big\{
g_{L,22,i}^{R,(1)}(\epsilon_2,\epsilon_0)
\big[h_R(\epsilon_0)(f_R^R(\epsilon_0)-f_R^A(\epsilon_0))
+h_L(\epsilon_0)f_R^A(\epsilon_0)
-h_L(\epsilon_0)f_R^R(\epsilon_2)\big]
\\
&+g_{L,22,i}^{A,(1)}(\epsilon_2,\epsilon_0)
\big[-h_L(\epsilon_2)f_R^A(\epsilon_0)
+h_L(\epsilon_2)f_R^R(\epsilon_2)
-h_R(\epsilon_2)(f_R^R(\epsilon_2)-f_R^A(\epsilon_2))\big]
\\
&+g_{L,22,i}^{\mathrm{an},(1)}(\epsilon_2,\epsilon_0)
\big[f_R^A(\epsilon_0)-f_R^R(\epsilon_2)\big]
\Big\},\qquad i=A,\Delta .
\end{aligned}
\label{eq:q2-int-explicit}
\end{equation}
\end{widetext}

\section{DC thermal response at second order}
\label{app:second-order-static}

The left-electrode Green's function obeys
$\check g_L\circ\check g_L=\check 1$, as stated in
Eq.~\eqref{eq:quasiclassical-normalization}. Write its expansion
in Eq.~\eqref{eq:green-second-order} by perturbative order as
$\check g_L=\check g_L^{(0)}+\alpha\check g_L^{(1)}
+\alpha^2\check g_L^{(2)}+O(\alpha^3)$.
Here $\check g_L^{(1)}$ collects the two harmonics at
$\pm2\omega$, while $\check g_L^{(2)}$ collects the dc
and $\pm4\omega$ terms, with their time factors as in
Eq.~\eqref{eq:green-second-order}. Multiplication gives
\begin{equation}
\begin{aligned}
 \check g_L\circ\check g_L={}&
 \check g_L^{(0)}\circ\check g_L^{(0)}
 \\
 &+\alpha\bigl[\check g_L^{(0)}\circ\check g_L^{(1)}
  +\check g_L^{(1)}\circ\check g_L^{(0)}\bigr]
 \\
 &+\alpha^2\bigl[\check g_L^{(0)}\circ\check g_L^{(2)}
  +\check g_L^{(2)}\circ\check g_L^{(0)}
 \\
 &\qquad+\check g_L^{(1)}\circ\check g_L^{(1)}\bigr]
  +O(\alpha^3).
\end{aligned}
\label{eq:dc-normalization-expansion}
\end{equation}
The first line equals $\check 1$. The second line vanishes
by normalization at order $\alpha$. The terms quadratic in $\alpha$ must sum to zero. Extracting
$\alpha^2$ and selecting the dc harmonic leaves
\begin{equation}
\begin{aligned}
 &\check g_L^{(0)}\delta\check g_{L,0}^{(2)}
  +\delta\check g_{L,0}^{(2)}\check g_L^{(0)}
 \\
 &+\check g_{L,2}^{(1)}\circ\check g_{L,-2}^{(1)}
  +\check g_{L,-2}^{(1)}\circ\check g_{L,2}^{(1)}=0.
\end{aligned}
\label{eq:dc-normalization-projection}
\end{equation}
The products of equal-sign first-order harmonics belong to the
$\pm4\omega$ equations. To display the two dc energy paths and
separate the $A$ and $\Delta$ responses of
Eq.~\eqref{eq:field-higgs-decomposition}, define
\begin{equation}
\begin{aligned}
 \check{\mathcal P}_{ij}(\epsilon)={}&
 \check g_{L,2,i}^{(1)}(\epsilon,\epsilon_{-2})
 \check g_{L,-2,j}^{(1)}(\epsilon_{-2},\epsilon)
 \\
 &+\check g_{L,-2,i}^{(1)}(\epsilon,\epsilon_2)
 \check g_{L,2,j}^{(1)}(\epsilon_2,\epsilon),
 \qquad i,j\in\{A,\Delta\}.
\end{aligned}
\label{eq:dc-sector-product}
\end{equation}
Here $\epsilon_{\pm2}=\epsilon\pm2\hbar\omega$. Expanding the
two first-order factors in Eq.~\eqref{eq:dc-normalization-projection}
gives
\begin{equation}
\begin{aligned}
 \check S_0&=\check S_{AA}+\check S_{A\Delta}
             +\check S_{\Delta\Delta},\\
 \check S_{AA}&=\check{\mathcal P}_{AA},\\
 \check S_{A\Delta}&=\check{\mathcal P}_{A\Delta}
                  +\check{\mathcal P}_{\Delta A},\\
 \check S_{\Delta\Delta}&=\check{\mathcal P}_{\Delta\Delta}.
\end{aligned}
\label{eq:dc-three-sources}
\end{equation}
The mixed source contains both matrix orders. For each sector,
the resulting dc Green's function used below is
\begin{equation}
 \delta\check g_{L,0,i}^{(2)}
 =-\frac12\check g_L^{(0)}\check S_i,
 \qquad i=AA,A\Delta,\Delta\Delta.
\label{eq:dc-normalization-solution}
\end{equation}
This expression gives the DC term generated by the products of opposite first-order harmonics in the normalization condition. 
Independent static corrections from the second-order Usadel equation and gap self-consistency are not included in the present calculation.
This satisfies Eq.~\eqref{eq:dc-normalization-projection}:
first-order normalization gives
$[\check g_L^{(0)},\check S_i]=0$, so the two terms
containing $\delta\check g_{L,0,i}^{(2)}$ each equal
$-\check S_i/2$.

For $x=R,A,K$, separate the normal and anomalous Nambu components
of this solution as in Appendix~\ref{app:first-order-current}:
\begin{equation}
 \delta\hat g_{L,0,i}^{x,(2)}
 =g_{L,03,i}^{x,(2)}\hat\tau_3
  +g_{L,02,i}^{x,(2)}i\hat M_{\phi_L}.
\label{eq:dc-nambu-components}
\end{equation}
For the equilibrium right electrode, use the coefficients
$n_R^{R,A}$ and $f_R^{R,A}$ introduced before
Eqs.~\eqref{eq:Nj} and \eqref{eq:Mj}, with
$\hat g_R^K=(\hat g_R^R-\hat g_R^A)h_R$.

Since the right Green's function is diagonal in energy, the dc
Keldysh commutator in Eq.~\eqref{Circuit_theory_thermalcurrent}
contains four products after extracting the overall factor $\alpha^2$:
\begin{equation}
\begin{aligned}
 \delta[\check g_L,\check g_R]_{\circ,0,i}^{K,(2)}={}&
 \delta\hat g_{L,0,i}^{R,(2)}\hat g_R^K
 +\delta\hat g_{L,0,i}^{K,(2)}\hat g_R^A
 \\
 &-\hat g_R^R\delta\hat g_{L,0,i}^{K,(2)}
 -\hat g_R^K\delta\hat g_{L,0,i}^{A,(2)}.
\end{aligned}
\label{eq:dc-keldysh-commutator}
\end{equation}
The normal--normal Nambu trace is $2$, the anomalous--anomalous
trace is $-2\cos\varphi$, and the mixed traces vanish. The four products therefore yield
\begin{equation}
\begin{aligned}
 &\operatorname{Tr}_N\delta[\check g_L,\check g_R]_{\circ,0,i}^{K,(2)}\\
 &\quad=2\Big\{(n_R^R-n_R^A)
   \big[h_R(g_{L,03,i}^{R,(2)}-g_{L,03,i}^{A,(2)})
       -g_{L,03,i}^{K,(2)}\big]\\
 &\qquad -(f_R^R-f_R^A)
   \big[h_R(g_{L,02,i}^{R,(2)}-g_{L,02,i}^{A,(2)})
       -g_{L,02,i}^{K,(2)}\big]\cos\varphi\Big\}.
\end{aligned}
\label{eq:dc-nambu-trace}
\end{equation}
The first and second terms on the right-hand side of Eq.~\eqref{eq:dc-nambu-trace} give the quasiparticle and phase-coherent interference contributions, respectively. For each sector,
\begin{equation}
 \dot Q_{0,i}^{(2)}(\varphi)
 =\dot Q_{0,i,\mathrm{qp}}^{(2)}
  -\dot Q_{0,i,\mathrm{int}}^{(2)}\cos\varphi.
\label{eq:dc-sector-decomposition}
\end{equation}
The three quasiparticle and interference pairs are, explicitly,
\begin{widetext}
\begin{equation}
\begin{aligned}
 \dot Q_{0,AA,\mathrm{qp}}^{(2)}
 ={}&\frac{\alpha^2G_t}{8e^2}\operatorname{Re}
 \int_{-\infty}^{\infty}d\epsilon\,\epsilon
 [n_R^R(\epsilon)-n_R^A(\epsilon)]
 \Big\{h_R(\epsilon)
 [g_{L,03,AA}^{R,(2)}(\epsilon)-g_{L,03,AA}^{A,(2)}(\epsilon)]
 -g_{L,03,AA}^{K,(2)}(\epsilon)\Big\},\\
 \dot Q_{0,AA,\mathrm{int}}^{(2)}
 ={}&\frac{\alpha^2G_t}{8e^2}\operatorname{Re}
 \int_{-\infty}^{\infty}d\epsilon\,\epsilon
 [f_R^R(\epsilon)-f_R^A(\epsilon)]
 \Big\{h_R(\epsilon)
 [g_{L,02,AA}^{R,(2)}(\epsilon)-g_{L,02,AA}^{A,(2)}(\epsilon)]
 -g_{L,02,AA}^{K,(2)}(\epsilon)\Big\}.
\end{aligned}
\label{eq:dc-AA-current}
\end{equation}
\begin{equation}
\begin{aligned}
 \dot Q_{0,A\Delta,\mathrm{qp}}^{(2)}
 ={}&\frac{\alpha^2G_t}{8e^2}\operatorname{Re}
 \int_{-\infty}^{\infty}d\epsilon\,\epsilon
 [n_R^R(\epsilon)-n_R^A(\epsilon)]
 \Big\{h_R(\epsilon)
 [g_{L,03,A\Delta}^{R,(2)}(\epsilon)-g_{L,03,A\Delta}^{A,(2)}(\epsilon)]
 -g_{L,03,A\Delta}^{K,(2)}(\epsilon)\Big\},\\
 \dot Q_{0,A\Delta,\mathrm{int}}^{(2)}
 ={}&\frac{\alpha^2G_t}{8e^2}\operatorname{Re}
 \int_{-\infty}^{\infty}d\epsilon\,\epsilon
 [f_R^R(\epsilon)-f_R^A(\epsilon)]
 \Big\{h_R(\epsilon)
 [g_{L,02,A\Delta}^{R,(2)}(\epsilon)-g_{L,02,A\Delta}^{A,(2)}(\epsilon)]
 -g_{L,02,A\Delta}^{K,(2)}(\epsilon)\Big\}.
\end{aligned}
\label{eq:dc-AD-current}
\end{equation}
\begin{equation}
\begin{aligned}
 \dot Q_{0,\Delta\Delta,\mathrm{qp}}^{(2)}
 ={}&\frac{\alpha^2G_t}{8e^2}\operatorname{Re}
 \int_{-\infty}^{\infty}d\epsilon\,\epsilon
 [n_R^R(\epsilon)-n_R^A(\epsilon)]
 \Big\{h_R(\epsilon)
 [g_{L,03,\Delta\Delta}^{R,(2)}(\epsilon)-g_{L,03,\Delta\Delta}^{A,(2)}(\epsilon)]
 -g_{L,03,\Delta\Delta}^{K,(2)}(\epsilon)\Big\},\\
 \dot Q_{0,\Delta\Delta,\mathrm{int}}^{(2)}
 ={}&\frac{\alpha^2G_t}{8e^2}\operatorname{Re}
 \int_{-\infty}^{\infty}d\epsilon\,\epsilon
 [f_R^R(\epsilon)-f_R^A(\epsilon)]
 \Big\{h_R(\epsilon)
 [g_{L,02,\Delta\Delta}^{R,(2)}(\epsilon)-g_{L,02,\Delta\Delta}^{A,(2)}(\epsilon)]
 -g_{L,02,\Delta\Delta}^{K,(2)}(\epsilon)\Big\}.
\end{aligned}
\label{eq:dc-DD-current}
\end{equation}
\end{widetext}

\bibliographystyle{apsrev4-2}
\bibliography{bibliography}

\end{document}